\documentclass[aps,prd,reprint,amsmath,amssymb,nofootinbib,showkeys]{revtex4-2}
\usepackage[T1]{fontenc}
\usepackage[utf8]{inputenc}
\usepackage{mathtools,mathrsfs}
\usepackage{booktabs}
\usepackage{graphicx}
\usepackage{xcolor}
\usepackage[unicode,colorlinks=true,linkcolor=blue!45!black,
  citecolor=blue!45!black,urlcolor=blue!55!black]{hyperref}
\hypersetup{pdftitle={A gauge theory correspondence for spatially flat FLRW cosmology},
  pdfsubject={Map between electromagnetism and geometry, matter and radiation source dynamics, and constant dark energy}}
\newcommand{\dd}{\mathop{}\mathrm{d}}
\newcommand{\kg}{\kappa_{\mathrm g}}
\newcommand{\calE}{\mathcal E}
\newcommand{\HH}{\mathcal H}
\newcommand{\FF}{\mathcal F}
\newcommand{\sI}{\mathcal I}

\begin{document}

\title{Towards a gauge theory correspondence for spatially flat FLRW cosmology}

\author{Yu-Cheng Wang$^{1,3,4}$}
\email
{wangyucheng25@mails.ucas.ac.cn}
\author{Jing-Rui Zhang$^{1,3,4}$}
\email
{zhangjingrui22@mails.ucas.ac.cn}

\author{Tucker Manton$^{1}$}
\email
{tucker_manton@ucas.ac.cn}

\author{Yun-Long Zhang$^{2,1}$}
\email
{zhangyunlong@nao.cas.cn}

\affiliation{$^{1}$ School of Fundamental Physics and Mathematical Sciences,  Hangzhou   Institute for Advanced Study, UCAS, Hangzhou 310024, China. }
\affiliation{$^{2}$ National Astronomical Observatories, Chinese Academy of Sciences, Beijing, 100101, China}
\affiliation{$^{3}$CAS Key Laboratory of Theoretical Physics, Institute of Theoretical Physics, Chinese Academy of Sciences, Beijing 100190, China.} 
\affiliation{$^{4}$Taiji Laboratory for Gravitational Wave Universe(Beijing/Hangzhou), University of Chinese Academy of Sciences, Beijing 100149, China.}

\begin{abstract}
Motivated by the classical double copy, we construct a theory of two Abelian gauge fields on auxiliary Minkowski spacetime whose homogeneous electric configurations reproduce spatially flat FLRW background dynamics. This is accomplished by identifying the dimensionless electric field in one of the gauge sectors with the conformal scale factor. The gauge action contains a higher-derivative current-squared term and a quartic field strength term. Remarkably, when the two electric fields are identical, we find that the gauge equations integrate to the Friedmann equations for separately conserved pressureless matter, radiation, and a cosmological constant. The matter and radiation density normalizations arise as integration constants from the gauge theory, and the coefficient from the quartic field strength term corresponds to the cosmological constant. For non-identical electric fields and non-vanishing cosmological constant, the Friedmann equation has two additional components that redshift as $a^{-1}$ and $a^{-2}$ respectively. Requiring only matter, radiation, and constant vacuum energy selects the identical field sector. This construction establishes an exact correspondence between a family of flat-space gauge configurations and $\Lambda$CDM background evolution.
\end{abstract}
\maketitle
\setcounter{tocdepth}{2}
\begingroup
\makeatletter
\let\frw@toc@pre\toc@pre
\def\toc@pre{%
  \frw@toc@pre
  \def\tocleft@section{2.8em}%
  \def\tocleft@subsection{4.4em}%
  \def\tocleft@subsubsection{6em}%
  \def\tocleft@pagenum{2.2em}%
}
\makeatother
\tableofcontents
\endgroup

\section{Introduction}
\label{sec:introduction}
Gauge theories and gravitational theories have many different, well-studied correspondences. The double copy, which is the central inspiration to this work, reveals deep connections between the two theories at the levels of perturbative amplitudes and classical solutions.
The Kawai-Lewellen-Tye relations express closed-string tree amplitudes as quadratic combinations of open-string amplitudes~\cite{KLT1986},
while color-kinematics duality further establishes the double copy structure relating gauge-theory and gravity amplitudes within quantum field theory~\cite{BCJ2008,BCJ2010,BCJProof,CovariantCK,BernReview2024}.
At the level of exact classical solutions, the Kerr-Schild (KS) double copy uses the KS expansion of the metric to map algebraically special gravitational solutions to gauge-field solutions~\cite{Monteiro2014,Luna2015,Luna2016Radiation,Bah2020Worldlines,Berman2019SelfDual,Elor2020NewmanPenrose,Alkac2021Lifshitz,Easson2023Isometries,Ortaggio2024Kundt,DempseyWeck2023Compactifying}.
For example, the charge density of a static, spherically symmetric configuration corresponds to the gravitational Komar energy density~\cite{RidgwayWise2016}.
This construction was subsequently extended to curved backgrounds, maximally symmetric spacetimes, and cosmological horizons~\cite{BahjatAbbas2017,CarrilloGonzalez2018,HeHuang2024}. The Weyl double copy, in turn, establishes a local correspondence between gravity and gauge fields through the Weyl curvature spinor, the Maxwell field-strength spinor, and the zeroth-copy scalar~\cite{Luna2019,Godazgar2021Waves,ChaconNagyWhite2021Twistor,LunaMoynihanWhite2022Locality,Han2022FreeFields,ZhaoMaoWu2025TypeD,Godazgar2021Asymptotic,MaoZhao2024Asymptotic,KeelerMantonMonga2020Fluids,KeelerMonga2025TypeII,WangZhangZhang2026Rindler}.
Its geometric foundation can be derived naturally in twistor space~\cite{White2021Twistor}.
Recent studies have further extended this framework to spacetimes with a cosmological constant and matter sources, thereby incorporating Ricci curvature and sourced gauge fields into the double copy relation~\cite{Han2022Lambda,Easson2021Sources,Easson2023EinsteinMaxwell,ArmstrongWilliams2025Sources}.

The spatially flat Friedmann-Lema\^itre-Robertson-Walker (FLRW) metric is conformally equivalent to the Minkowski metric.
Its Weyl tensor vanishes identically, and the background evolution is fully determined by the conformal factor and Ricci curvature through the Einstein equations~\cite{CarrollGR}.
A map based solely on Weyl curvature therefore cannot describe such cosmological backgrounds. For an FLRW background containing matter, radiation, and a cosmological
constant~\cite{CarrollLambda,PeeblesRatra}, establishing a single copy correspondence
requires encoding the matter and dark-energy degrees of freedom carried
by the conformal factor and Ricci curvature in the gauge field and its source.

Several approaches to double copy constructions for cosmological backgrounds have been explored~\cite{ConvolutiondS}. The background-field amplitude approach establishes a correspondence between pair-production amplitudes in gauge and gravitational backgrounds, yielding FLRW backgrounds accompanied by a dilaton field~\cite{IldertonLindved2024Backgrounds}. The self-dual cosmology approach uses conformally coupled scalars and a kinematic algebra~\cite{SelfDualKinematic} to map self-dual Yang-Mills solutions on FLRW backgrounds to self-dual gravitational solutions, including radiation-dominated and coasting as special cases~\cite{CarrilloGonzalezLipsteinNagy2024Cosmology}. The latter refers to an expanding universe where the scale factor grows linearly with cosmic time,
\(a(t)\propto t\). In addition, the complexified $SU(2)$ approach relates specific non-Abelian gauge-field configurations to four-dimensional conformally flat gravitational solutions with traceless matter sources through a common scalar function, establishing a nonperturbative correspondence between $SU(2)$ gauge fields and FLRW spacetimes containing radiation and dark energy~\cite{ArmstrongWilliams2026Nonperturbative,ArmstrongWilliams2026Spinors}.

On the other hand, electromagnetic scalar invariants provide basic structures for constructing gauge-invariant local couplings,
such as the operators quartic in the field strength in the Heisenberg-Euler effective action~\cite{HE1936,Schwinger1951,Dunne2004}.
Nonlinear electrodynamics is also widely used to study effective optical metrics~\cite{NovelloGeometry2000,OpticalMetrics}, nonsingular cosmological backgrounds~\cite{DeLorenciFRW2002,NonSingularEM}, and mechanisms of accelerated expansion~\cite{NovelloAcceleration2004}.

Combining these ideas, this paper proposes an FLRW construction based on a sourced Abelian gauge field $A_\mu$. We show that a Maxwell theory with higher derivative operators reproduces FLRW dynamics when the invariant $F^2$ is identified with the conformal factor. The gauge configuration is a time-dependent electric field defined on an auxiliary Minkowski spacetime, similar to the first approaches to the classical double copy.
For a matter-radiation background with $\Lambda=0$, separate energy conservation of the two components is equivalent to the four-current satisfying the evolution equation $j''=0$ in conformal time.
This yields the initial-data map, density positivity conditions, and exact background solution. We then introduce a second gauge field $B_\mu$ and realize this higher-order source dynamics through a two-field action combining a Maxwell term for the source field with a Podolsky current-squared term~\cite{Podolsky1942,PodolskySchwed1948,Gratus2015}.
Under the condition of identical electric fields, the conserved generalized momentum and Noether energy~\cite{Noether1918,Townsend2016} of the source field correspond to the density normalization constants of matter and radiation, respectively.
Furthermore, we construct a quartic field-strength coupling for the source field from the equation for the source current an analyze the dynamical evolution of general two-field configurations. This quartic coupling on the gauge side provides a cosmological constant $\Lambda$ on the gravity side. 

For a homogeneous purely electric configuration, the constant difference between the two electric fields is characterized by the dimensionless parameter $\delta=({E_A}-E_B)/\calE$.
When $\Lambda>0$, $\delta\ne0$ induces additional effective components in the Friedmann equation that redshift as $a^{-1}$ and $a^{-2}$.
Requiring a non-static background to contain only matter, radiation, and constant dark energy uniquely selects the condition of identical electric fields $\delta=0$.
Under this gauge-invariant condition, the gauge choice $A_\mu=B_\mu$ consistently truncates the theory to a single-field action consisting of a current-squared term and a quartic field-strength term. The matter and radiation densities are then given by integration constants, while the cosmological constant is determined by the quartic coupling coefficient.

This paper is organized as follows. Section~\ref{sec:cosmology} reviews the spatially flat FLRW background and the conservation laws for matter, radiation, and vacuum energy. Section~\ref{sec:source-action} derives the covariant field equations of the two-field gauge theory and identifies the conserved quantities of its homogeneous electric configurations. Section~\ref{sec:framework} relates the electric field to the conformal factor, derives the Friedmann equations and the density normalizations, and gives the initial-data map and representative solutions. Section~\ref{sec:general-frw} treats non-identical electric fields and a general source-field Maxwell coefficient, and gives an interpretation of the resulting effective gravitational components.
Section~\ref{sec:conclusions} summarizes the results and discusses extensions.

\section{FLRW background and $\Lambda$CDM universe}
\label{sec:cosmology}

For a spatially flat FLRW universe containing matter, radiation, and vacuum energy, the Friedmann equation determines how each component contributes to the expansion~\cite{FriemanDE,FaraoniFluids}. In conformal time, these contributions enter $a'^2$ as terms proportional to $a$, $1$, and $a^4$, respectively. We derive this form from the Einstein equations and the separate conservation of matter and radiation. It provides the background equation that the gauge theory must reproduce and identifies the two density normalizations whose electromagnetic origin we seek.

\subsection{Metric and Friedmann equations}
\label{subsec:flrw-geometry}

A single scale factor $a$ describes the expansion of a spatially flat FLRW background. We use natural units $c=\hbar=1$, metric signature $(-,+,+,+)$, and gravitational coupling $\kg=8\pi G_{\mathrm N}$, where $G_{\mathrm N}$ is Newton's gravitational constant. Let $t$ be the proper time of comoving observers and $\mathbf x$ the comoving spatial coordinates. On an interval where $a>0$, the conformal time defined by $\dd\eta=\dd t/a$ allows us to write the line element as
\begin{equation}
 \dd s^2=-\dd t^2+a^2\dd\mathbf x^2
        =a^2(-\dd\eta^2+\dd\mathbf x^2).
 \label{eq:frw-conformal-metric}
\end{equation}
Thus $g_{\mu\nu}=a^2\eta_{\mu\nu}$ in the coordinates $x^\mu=(\eta,\mathbf x)$, with $\eta_{\mu\nu}=\operatorname{diag}(-1,1,1,1)$. Dots and primes denote derivatives with respect to $t$ and $\eta$, respectively. Since $\dd/{\dd\eta}=a\dd/{\dd t}$, the Hubble parameters associated with these time coordinates obey
\begin{equation}
 H=\frac{\dot a}{a}=\frac{a'}{a^2},\qquad
 \HH=\frac{a'}{a}=aH.
 \label{eq:time-current-map}
\end{equation}
Here $H$ is the Hubble parameter in cosmic time $t$ and $\HH$ its conformal time counterpart $\eta$.

  Our sign convention for the curvature is
\begin{equation}
 \begin{aligned}
 R^\rho{}_{\sigma\mu\nu}
 =\partial_\mu\Gamma^\rho_{\nu\sigma}
 -\partial_\nu\Gamma^\rho_{\mu\sigma}
 +\Gamma^\rho_{\mu\lambda}\Gamma^\lambda_{\nu\sigma}
 -\Gamma^\rho_{\nu\lambda}\Gamma^\lambda_{\mu\sigma}.
 \end{aligned}
 \label{eq:riemann-convention}
\end{equation}
The first derivatives of the metric satisfy $\partial_\lambda g_{\mu\nu}=2\HH\delta^0_\lambda g_{\mu\nu}$. Substitution in the Levi-Civita connection yields
\begin{equation}
 \Gamma^\rho_{\mu\nu}
 =\HH\bigl(\delta^\rho_\mu\delta^0_\nu
 +\delta^\rho_\nu\delta^0_\mu-\eta_{\mu\nu}\eta^{\rho0}\bigr).
 \label{eq:conformal-connection}
\end{equation}
The nonzero components are $\Gamma^0_{00}=\HH$, $\Gamma^0_{ij}=\HH\delta_{ij}$, and $\Gamma^i_{0j}=\Gamma^i_{j0}=\HH\delta^i_j$. Latin indices $i,j$ run over the three spatial coordinates. Contracting Eq.~\eqref{eq:riemann-convention} according to $R_{\sigma\nu}=R^\rho{}_{\sigma\rho\nu}$ gives $R_{0i}=0$ and
\begin{equation}
 \begin{aligned}
 R_{00}&=-3\HH'=-3\left(\frac{a''}a-\frac{a'^2}{a^2}\right),\\
 R_{ij}&=\bigl(\HH'+2\HH^2\bigr)\delta_{ij}
 =\left(\frac{a''}a+\frac{a'^2}{a^2}\right)\delta_{ij}.
 \end{aligned}
 \label{eq:ricci}
\end{equation}
The trace with the inverse metric $g^{\mu\nu}=a^{-2}\eta^{\mu\nu}$ gives the four-dimensional Ricci scalar as
\begin{equation}
 R[g]=a^{-2}\bigl(-R_{00}+\delta^{ij}R_{ij}\bigr)=\frac{6a''}{a^3}.
 \label{eq:flrw-ricci-scalar}
\end{equation}

The comoving time slices are intrinsically flat, while the four-dimensional curvature depends on the evolution of the scale factor. Forming $G_{\mu\nu}=R_{\mu\nu}-g_{\mu\nu}R[g]/2$ gives
\begin{equation}
 \begin{aligned}
 G_{00}&=3\HH^2=3\frac{a'^2}{a^2},\qquad G_{0i}=0,\\
 G_{ij}&=-\bigl(2\HH'+\HH^2\bigr)\delta_{ij}
 =\left(\frac{a'^2}{a^2}-2\frac{a''}a\right)\delta_{ij}.
 \end{aligned}
 \label{eq:einstein-tensor}
\end{equation}

Spatial homogeneity and isotropy set the total energy flux and anisotropic stress measured by comoving observers to zero. In terms of its total energy density $\rho$ and isotropic pressure $p$, the effective stress-energy tensor takes the form
\begin{equation}
 T^{\mathrm{eff}}_{\mu\nu}=(\rho+p)u_\mu u_\nu+p g_{\mu\nu},
 \label{eq:effective-source}
\end{equation}
where $u^\mu=a^{-1}(1,0,0,0)$ and $u_\mu u^\mu=-1$. The temporal and spatial components are
\begin{equation}
 T^{\mathrm{eff}}_{00}=a^2\rho,\qquad T^{\mathrm{eff}}_{ij}=a^2p\,\delta_{ij}.
 \label{eq:effective-fluid-components}
\end{equation}

The $00$ component of the Einstein equations $G_{\mu\nu}=\kg T^{\mathrm{eff}}_{\mu\nu}$ relates $H^2$ to the total density. Combining it with the spatial components and using $\ddot a/a=(aa''-a'^2)/a^4$ gives the cosmic-time Friedmann and acceleration equations in the form
\begin{equation}
 H^2=\frac{\kg}{3}\rho,\qquad
 \frac{\ddot a}{a}=-\frac{\kg}{6}(\rho+3p).
 \label{eq:cosmic-friedmann-accel}
\end{equation}

Conversely, for a given $a(\eta)$ solving the same temporal and spatial equations for the effective density and pressure gives
\begin{equation}
 \rho=\frac{3a'^2}{\kg a^4},\qquad
 p=\frac{a'^2-2aa''}{\kg a^4}.
 \label{eq:rho-p-geometry}
\end{equation}
These expressions also relate the stress-energy trace to the second conformal-time derivative of $a$. Since $T^\mu{}_{\mu}=-\rho+3p$, one finds
\begin{equation}
 R[g]=\kg(\rho-3p),\qquad
 a''=\frac{\kg}{6}a^3(\rho-3p).
 \label{eq:flrw-trace-source}
\end{equation}

The contracted Bianchi identity $\nabla_\mu G^{\mu\nu}=0$ enforces covariant conservation of the total stress-energy tensor. Its projection along $u^\mu$, with $\nabla_\mu u^\mu=3H$, gives $\dot\rho+3H(\rho+p)=0$. In conformal time this equation reads
\begin{equation}
 \rho'+3\HH(\rho+p)=0.
 \label{eq:total-conservation}
\end{equation}
For a fluid element of unit comoving coordinate volume, this equation reads $\dd(\rho a^3)=-p\dd(a^3)$. The change in its energy is the pressure work associated with the expansion.

\subsection{Matter, radiation, and vacuum energy}
\label{subsec:cosmological-fluids}

Consider first a background containing pressureless matter and isotropic radiation, whose respective equations of state are
\begin{equation}
 p_m=0,\qquad p_r=\tfrac13\rho_r.
 \label{eq:component-equations-of-state}
\end{equation}
We now assume that matter and radiation exchange no energy, so that $\nabla_\mu T_i^{\mu\nu}=0$ holds for each component $i$~\cite{FaraoniFluids}.
Then Eq.~\eqref{eq:total-conservation} by itself constrains their sum. Substituting their equations of state into the separate continuity equations gives
\begin{equation}
 \begin{aligned}
 \rho_m'+3\HH\rho_m=0 &\quad\Longleftrightarrow\quad (a^3\rho_m)'=0,\\
 \rho_r'+4\HH\rho_r=0 &\quad\Longleftrightarrow\quad (a^4\rho_r)'=0.
 \end{aligned}
 \label{eq:separate-conservation}
\end{equation}

Eq.~\eqref{eq:separate-conservation} shows that $a^3\rho_m$ and $a^4\rho_r$ are conserved. Normalizing the scale factor to $a_0=1$ today gives $\rho_m=\rho_{m0}/a^3$ and $\rho_r=\rho_{r0}/a^4$, where $\rho_{m0}$ and $\rho_{r0}$ are the present-day densities. For matter, $a^3\rho_m$ is the rest mass per unit comoving volume. For freely propagating radiation, the number density falls as $a^{-3}$ and the energy of each quantum redshifts as $a^{-1}$, giving $\rho_r\propto a^{-4}$~\cite{FaraoniFluids,Deshpande2024SuperWIMPs}.
We define the rescaled constants
\begin{equation}
 \tilde{\rho}_{m0}\equiv\frac{\kappa_g}{3}\rho_{m0},
 \qquad
 \tilde{\rho}_{r0}\equiv\frac{\kappa_g}{3}\rho_{r0}.
 \label{eq:constants-initial}
\end{equation}

Now we include a constant vacuum energy density $\rho_\Lambda=\Lambda/\kg$, with $\Lambda\ge0$, in the total stress-energy tensor~\cite{CarrollLambda,WeinbergCC}. 
Its pressure is $p_\Lambda=-\rho_\Lambda$, and its continuity equation reduces to
\begin{equation}
 \rho_\Lambda'+3\HH(\rho_\Lambda+p_\Lambda)
 =\rho_\Lambda'=0.
 \label{eq:constant-vacuum-continuity}
\end{equation}

The total energy density and pressure are now $\rho=\rho_m+\rho_r+\rho_\Lambda$ and $p=\rho_r/3-\rho_\Lambda$. Substituting these densities into Eq.~\eqref{eq:rho-p-geometry}
and using Eq.~\eqref{eq:constants-initial} gives
\begin{equation}
 a'^2=\tilde{\rho}_{m0} a+\tilde{\rho}_{r0}+\frac{\Lambda}{3}a^4,
 \label{eq:de-target}
\end{equation}
where the linear, constant, and quartic terms arise from matter, radiation, and vacuum energy, respectively. Since the radiation stress-energy tensor 
is traceless, only matter and vacuum energy contribute to 
the trace equation. Eq.~\eqref{eq:flrw-trace-source} then yields
\begin{equation}
 a''=\frac{1}{2}\tilde{\rho}_{m0}+\frac{2\Lambda}{3}a^3.
 \label{eq:de-target-acceleration}
\end{equation}
Taking one further conformal-time derivative removes the constant matter contribution and leaves
\begin{equation}
 a'''=2\Lambda a^2a'.
 \label{eq:de-target-third}
\end{equation}
Note that only $\Lambda$ appears explicitly in this third-order equation, and two integrations and the initial data recover the matter and radiation components. 
In Sec.~\ref{sec:framework}, we will derive the same third-order equation from the gauge dynamics and the conformal map and identify the two constants in gauge variables.

\section{Constructing the gauge theory}
\label{sec:source-action}

\subsection{Two Abelian  gauge fields}
\label{subsec:action}

On an auxiliary Minkowski spacetime, we introduce two Abelian gauge fields $A_\mu$ and $B_\mu$, with field strengths $F_{\mu\nu}=2\partial_{[\mu}A_{\nu]}$ and $\mathcal F_{\mu\nu}=2\partial_{[\mu}B_{\nu]}$, respectively. We use $B_\mu$ to construct the current that sources $A_\mu$,
\begin{equation}
 J^\mu[B]\equiv\partial_\nu\mathcal F^{\mu\nu}.
 \label{eq:source-potential}
\end{equation}
Antisymmetry of $\FF^{\mu\nu}$ gives $\partial_\mu J^\mu[B]\equiv0$. We couple this current to $A_\mu$ and give the source field its own dynamics through a Maxwell term, a Podolsky current-squared term~\cite{Podolsky1942,PodolskySchwed1948,CanonicalPodolsky}, and a quartic field-strength interaction. The resulting action is
\begin{equation}
 \begin{aligned}
 S_\Lambda[A,B]&=\int\dd^4x\Bigl[
 -\frac14F_{\mu\nu}F^{\mu\nu}+A_\mu J^\mu[B]\\
 &\qquad-\frac14\FF_{\mu\nu}\FF^{\mu\nu}
  +\frac{\ell^2}{2}J_\mu[B]J^\mu[B]\\
 &\qquad+\frac{\ell^2\Lambda}{24\calE^2}
       (\FF_{\mu\nu}\FF^{\mu\nu})^2\Bigr] .
 \end{aligned}
 \label{eq:de-complete-action}
\end{equation}
Here $\ell>0$ sets the length scale of the higher-derivative term, $\calE>0$ is a reference electric field strength, and $\Lambda$ controls the quartic coupling.

In order to obtain equations of motion, we vary $A_\mu$ and $B_\mu$ independently in Eq.~\eqref{eq:de-complete-action}. 
Integrating the derivatives of $\delta B_\mu$ by parts and using $\partial_\mu J^\mu=0$, we obtain the primary and source field equations, respectively, in the form
\begin{align}
 \partial_\nu F^{\mu\nu}&=J^\mu[B],
 \label{eq:de-A-variation}\\
- \partial_\nu F^{\mu\nu}+J^\mu[B]&=-\ell^2\Box J^\mu[B]
 +\frac{\ell^2\Lambda}{3\calE^2}\,
 \partial_\nu\!\left[(\FF_{\rho\sigma}\FF^{\rho\sigma})\FF^{\mu\nu}\right],
 \label{eq:de-B-variation}
\end{align}
where we denote the flat-spacetime wave operator as
$\Box=\eta^{\mu\nu}\partial_\mu\partial_\nu=-\partial_\eta^2+\nabla^2$.
Eq.~\eqref{eq:de-A-variation}, together with the identity $\partial_{[\lambda}F_{\mu\nu]}=0$, gives the sourced Maxwell equations~\cite{HehlMaxwell}. In Eq.~\eqref{eq:de-B-variation}, the coupling $A_\mu J^\mu[B]$ contributes $\partial_\nu F^{\mu\nu}$ and the source Maxwell term contributes $-J^\mu[B]$. These terms cancel by the primary field equation, leaving
\begin{equation}
 \Box J^\mu[B]=\frac{\Lambda}{3\calE^2}\,
 \partial_\nu\!\left[(\FF_{\rho\sigma}\FF^{\rho\sigma})\FF^{\mu\nu}\right].
 \label{eq:de-covariant-current}
\end{equation}
The quartic interaction therefore supplies the field-dependent term in the current equation.

\subsection{Homogeneous gauge configuration}
\label{subsec:map}

Motivated by the spatial homogeneity of the FLRW metric,
we adopt the ansatz $F_{\mu\nu}=q(\eta)C_{\mu\nu}$, where
$C_{\mu\nu}$ is a constant antisymmetric tensor.
The electric and magnetic fields then share a common time-dependent amplitude and can be written as
\begin{equation}
 \mathbf E_A=q(\eta)\mathbf e_0,\qquad \mathbf B=q(\eta)\mathbf b_0.
 \label{eq:homogeneous-field-ansatz}
\end{equation}
Here $\mathbf B$ denotes the magnetic field.  Spatial homogeneity makes the curl of the electric field vanish, so the Bianchi identity $\mathbf B'+\nabla\times\mathbf E_A=0$ reduces to
\begin{equation}
 \mathbf B'=q'(\eta)\mathbf b_0=0.
 \label{eq:homogeneous-bianchi-constraint}
\end{equation}
If $q(\eta)$ varies in time, the constant vector $\mathbf b_0$ must vanish. Thus, within the common-amplitude ansatz, we obtain
\begin{equation}
\mathbf b_0=0,\qquad\mathbf B=0\qquad (q'(\eta)\not\equiv0).
 \label{eq:vanishing-magnetic-field}
\end{equation}
Similarly, we take the source field $B_\mu$ to be homogeneous and purely electric along the same spatial axis. Choosing temporal gauge and orienting the $z$ axis along the fields, the gauge fields take the form
\begin{equation}
A_\mu=(0,0,0,\mathcal A(\eta)),\qquad B_\mu=(0,0,0,\mathcal B(\eta)).
 \label{eq:homogeneous-gauge-ansatz}
\end{equation}
It is worth noting that they depend only on conformal time $\eta$, a property that will give isotropic spatial geometry under the metric map in Sec.~\ref{sec:framework}. 
The product rule expresses the source coupling as 
\begin{equation}
A_\mu J^\mu[B]
 =\partial_\nu(A_\mu\FF^{\mu\nu})+\tfrac12F_{\mu\nu}\FF^{\mu\nu}.
 \label{eq:gauge-coupling-divergence}
\end{equation}
 We write $A_\mu^{(0)}=A_\mu-B_\mu$ and $F_{\mu\nu}^{(0)}=F_{\mu\nu}-\FF_{\mu\nu}$. The coupling and the two Maxwell terms combine to give $-F_{\mu\nu}^{(0)}F^{(0)\mu\nu}/4$. The action in Eq.~\eqref{eq:de-complete-action} then becomes
 \begin{align}
 S_\Lambda[A,B]\simeq\int\dd^4x\Bigl[&
 -\frac14 F_{\mu\nu}^{(0)}F^{(0)\mu\nu}
 +\frac{\ell^2}{2}J_\mu[B]J^\mu[B]\nonumber\\
 &+\frac{\ell^2\Lambda}{24\calE^2}(\FF_{\mu\nu}\FF^{\mu\nu})^2\Bigr],
 \label{eq:de-diagonal-action}
\end{align}
where we use $\simeq$ for equality up to a total divergence. This action separates in the independent variables $(A^{(0)},B)$.

For the homogeneous gauge fields, $\FF_{\mu\nu}\FF^{\mu\nu}=-2(\mathcal B')^2$ and $J^z=\mathcal B''$. Substituting Eq.~\eqref{eq:homogeneous-gauge-ansatz} and dividing out the spatial volume gives the reduced Lagrangian as
\begin{equation}
 \begin{split}
 L(\mathcal A,\mathcal B)\simeq{}&
 \frac12(\mathcal A'-\mathcal B')^2
 +\frac{\ell^2}{2}(\mathcal B'')^2
 +\frac{\ell^2\Lambda}{6\calE^2}(\mathcal B')^4.
 \end{split}
 \label{eq:gauge-two-potential-lagrangian}
\end{equation}
In terms of the first derivatives of the gauge fields, the electric fields are
\begin{equation}
 E_A=-\mathcal A',\qquad E_B=-\mathcal B'.
 \label{eq:homogeneous-electric-fields}
\end{equation}
The definition of the source in Eq.~\eqref{eq:source-potential} gives $J^\mu=(0,0,0,j)$ with $j=\mathcal B''=-E_B'$. Variation of $\mathcal A$ gives $(\mathcal A'-\mathcal B')'=0$. The balance between conduction and displacement currents in the primary Maxwell equation thus reads
\begin{equation}
 j=\mathcal B''=\mathcal A''=-E_A'.
 \label{eq:current-electric}
\end{equation}
Spatial homogeneity also gives $\partial_\mu J^\mu=\partial_z j=0$, which
allows $j$ to vary in time. With $\mathcal C=\mathcal A-\mathcal B$, the equation $\mathcal C''=0$ implies
\begin{equation}
 E_A-E_B=-\mathcal C'=\text{constant}.
 \label{eq:homogeneous-electric-offset}
\end{equation}
This constant is the initial electric field of the free difference mode. It is gauge invariant and distinguishes identical field solutions from non-identical field solutions, as discussed in Sec.~\ref{sec:general-frw}.

The case $\Lambda=0$ corresponds to a matter-radiation background under the identical field map developed below. In this limit, the quartic interaction vanishes and the action reduces to
\begin{equation}
 S_{0}\simeq\int\dd^4x\left[-\frac14F^{(0)}_{\mu\nu}F^{(0)\mu\nu}
              +\frac{\ell^2}{2}J_\mu[B]J^\mu[B]\right].
 \label{eq:diagonal-action}
\end{equation}
 Then the free Maxwell equation for the difference field and the equation for the source current read
\begin{equation}
 \partial_\nu F^{(0)\mu\nu}=0,\qquad \Box J^\mu[B]=0.
 \label{eq:diagonal-field-equations}
\end{equation}

\subsection{Identical fields and conserved charges}
\label{subsec:gauge-integrals}

Here we choose initial data with $E_A(\eta_0)=E_B(\eta_0)$. Then Eq.~\eqref{eq:homogeneous-electric-offset} preserves this equality throughout the evolution. Since both fields are purely electric along the same axis, identical electric fields imply $F^{(0)}_{\mu\nu}=0$. 
The gauge field difference is then a gradient, and independent Abelian gauge transformations allow us to choose
\begin{equation}
 F_{\mu\nu}=\FF_{\mu\nu}\quad\Longrightarrow\quad
 A_\mu=B_\mu\quad(\text{gauge choice}).
 \label{eq:de-matching-gauge}
\end{equation}
This choice implies $A_\mu^{(0)}=0$, which satisfies the independent source-free field equation, and the diagonal action contains no term linear in this difference field. The remaining source-field dynamics therefore defines a consistent truncation. Denoting the common gauge field by $A_\mu$ in Eq.~\eqref{eq:de-diagonal-action} gives
\begin{equation}
 \begin{aligned}
S_\Lambda[A]\simeq\int\dd^4x\Bigl[&
 \frac{\ell^2}{2}J_\mu[A]J^\mu[A]
 +\frac{\ell^2\Lambda}{24\calE^2}(F_{\mu\nu}F^{\mu\nu})^2\Bigr].
 \end{aligned}
 \label{eq:de-matched-action}
\end{equation}
Here $J^\mu[A]=\partial_\nu F^{\mu\nu}$.
On the identical field solution $E_B=E_A=-\mathcal B'$ and $j=\mathcal B''$, so Eq.~\eqref{eq:gauge-two-potential-lagrangian} reduces to
\begin{equation}
 L_B(\mathcal B',\mathcal B'')=
 \frac{\ell^2}{2}(\mathcal B'')^2
 +\frac{\ell^2\Lambda}{6\calE^2}(\mathcal B')^4 .
 \label{eq:de-reduced-lagrangian}
\end{equation}
Here the dynamical variable in the variation is the gauge field $\mathcal B$. Although the Lagrangian in Eq.~\eqref{eq:de-reduced-lagrangian} can be expressed in terms of $E_A$ and $E_A'$, the variation $\delta E_A=-(\delta\mathcal B)'$ remains the derivative of a field variation. Keeping this relation retains the conserved charge associated with a constant shift of the field. For a Lagrangian with second derivatives we may fix $\mathcal B$ and $\mathcal B'$ at the time endpoints. Two integrations by parts give $-\dd(\partial L_B/\partial\mathcal B')/\dd\eta+\dd^2(\partial L_B/\partial\mathcal B'')/\dd\eta^2=0$, with
\begin{equation}
\frac{\partial L_B}{\partial\mathcal B'}=
 \frac{2\ell^2\Lambda}{3\calE^2}(\mathcal B')^3,\qquad
 \frac{\partial L_B}{\partial\mathcal B''}=\ell^2\mathcal B'' .
 \label{eq:gauge-noether-derivatives}
\end{equation}
Since $L_B$ has no explicit dependence on $\mathcal B$, the Euler-Lagrange equation takes the form of a conservation law $(p_{\mathcal B}^{(\Lambda)})'=0$. By Noether's theorem~\cite{Noether1918,Townsend2016}, the corresponding conserved quantity is the generalized canonical momentum associated with constant shifts of $\mathcal B$. Using Eq.~\eqref{eq:gauge-noether-derivatives}, we obtain
\begin{equation}
 \begin{aligned}
 p_{\mathcal B}^{(\Lambda)}
 &=\frac{\partial L_B}{\partial\mathcal B'}
 -\frac{\dd}{\dd\eta}
 \frac{\partial L_B}{\partial\mathcal B''}\\
 &=\frac{2\ell^2\Lambda}{3\calE^2}
 (\mathcal B')^3-\ell^2\mathcal B'''.
 \end{aligned}
\end{equation}
Under the identical field condition, we have
\begin{equation}
 \mathcal B'=-E_B=-E_A,\qquad
 \mathcal B''=j,\qquad
 \mathcal B'''=j'.
\end{equation}
The conserved momentum can therefore be expressed in terms of the electric field and current as
\begin{equation}
 p_{\mathcal B}^{(\Lambda)}
 =-\frac{2\ell^2\Lambda}{3\calE^2}E_A^3-\ell^2j'.
 \label{eq:gauge-generalized-momentum}
\end{equation}
Differentiating the generalized momentum and applying the
conservation law together with Eq.~\eqref{eq:current-electric},
we obtain the current equation
\begin{equation}
 j''=\frac{2\Lambda}{\calE^2}E_A^2 j.
 \label{eq:gauge-current-electric-equation}
\end{equation}
The $z$ component of Eq.~\eqref{eq:de-covariant-current} provides a check. For homogeneous electric fields, $\Box J^z=-j''$ and $(\FF_{\rho\sigma}\FF^{\rho\sigma})\FF^{z0}=2E_B^3$. Since $E_B'=-j$, the derivative in this component is $(2E_B^3)'=-6E_B^2j$. Setting $E_B=E_A$ recovers Eq.~\eqref{eq:gauge-current-electric-equation}. Conversely, using $j'=-E_A''$ in the conserved momentum gives the first integral in the form
\begin{equation}
 \ell^2 E_A''=p_{\mathcal B}^{(\Lambda)}
       +\frac{2\ell^2\Lambda}{3\calE^2}E_A^3.
 \label{eq:gauge-momentum-first-integral}
\end{equation}
The second conserved quantity follows from invariance under translations of conformal time $\eta$. For a Lagrangian with second derivatives the Noether energy contains an additional term involving $\partial L_B/\partial\mathcal B''$. The energy per unit auxiliary spatial volume is
\begin{equation}
 \begin{split}
 \mathcal H_B^{(\Lambda)}
 &=p_{\mathcal B}^{(\Lambda)}\mathcal B'
   +\frac{\partial L_B}{\partial\mathcal B''}\mathcal B''-L_B\\
 &=-p_{\mathcal B}^{(\Lambda)}E_A+\frac{\ell^2}{2}j^2
   -\frac{\ell^2\Lambda}{6\calE^2}E_A^4 .
 \end{split}
 \label{eq:gauge-noether-energy}
\end{equation}
Differentiation cancels the terms proportional to $\mathcal B''$ and $\mathcal B'''$ by Eq.~\eqref{eq:gauge-generalized-momentum}, leaving $(\mathcal H_B^{(\Lambda)})'=\mathcal B'(p_{\mathcal B}^{(\Lambda)})'=0$. 
Using Eq.~\eqref{eq:current-electric} and solving for the first derivative gives
\begin{equation}
 E_A'^2=\frac{2\mathcal H_B^{(\Lambda)}}{\ell^2}
       +\frac{2p_{\mathcal B}^{(\Lambda)}}{\ell^2}E_A
       +\frac{\Lambda}{3\calE^2}E_A^4.
 \label{eq:gauge-energy-first-integral}
\end{equation}
In the limit $\Lambda=0$, Eq.~\eqref{eq:gauge-current-electric-equation} reduces to $j''=0$,
which is equivalent to $\mathcal B''''=0$. The charges reduce to $p_{\mathcal B}=-\ell^2j'$ and $\mathcal H_B=-p_{\mathcal B}E_A+\ell^2j^2/2$. For a given action their values are fixed by the initial data. Section~\ref{sec:framework} identifies their respective cosmological density normalizations.

\section{From gauge theory to $\Lambda$CDM universe}
\label{sec:framework}

\subsection{Field-strength and scale factor}
\label{subsec:maxwell}

We consider the identical field solutions of Sec.~\ref{sec:source-action} with $E_A=E_B>0$. Writing the source-field Maxwell term as $-(c_B/4)\FF_{\mu\nu}\FF^{\mu\nu}$ defines the dimensionless coefficient $c_B$, which equals unity in the action of Eq.~\eqref{eq:de-complete-action}. We seek to construct the conformal factor of the physical metric from a local algebraic invariant of the field strength. In four dimensions the two quadratic Lorentz invariants are $F_{\mu\nu}F^{\mu\nu}$ and $F_{\mu\nu}\widetilde F^{\mu\nu}$, where $\widetilde F^{\mu\nu}$ is the Hodge dual
and indices are raised with the auxiliary Minkowski metric. The invariant $F_{\mu\nu}\widetilde F^{\mu\nu}$ vanishes for a purely electric configuration, and the invariant $F_{\mu\nu}F^{\mu\nu}$ fixes the Maxwell Lagrangian density through
\begin{equation}
 F_{\mu\nu}F^{\mu\nu}=-2E_A^2,\qquad \mathcal L_{\mathrm M}=\frac{E_A^2}{2}.
 \label{eq:pure-electric-invariant}
\end{equation}
Let $\mathcal L_0=\calE^2/2$ be the reference energy density. On the domain $\sI>0$ we define the map from field strength to metric by
\begin{equation}
 \sI\equiv \frac{\mathcal L_{\mathrm M}}{\mathcal L_0}
       =-\frac{F_{\mu\nu}F^{\mu\nu}}{2\calE^2},\qquad
 g_{\mu\nu}=\sI\eta_{\mu\nu}.
 \label{eq:metric-map}
\end{equation}
Comparing Eq.~\eqref{eq:metric-map} with the FLRW metric in Eq.~\eqref{eq:frw-conformal-metric} and substituting \eqref{eq:pure-electric-invariant} gives $a^2=E_A^2/\calE^2$. Taking the positive root and using 
Eq.~\eqref{eq:current-electric} then gives
\begin{equation}
 a=\frac{E_A}{\calE},\qquad j=-\calE a'.
 \label{eq:frw-map}
\end{equation}
Although the auxiliary field selects a spatial direction, the metric depends only on the homogeneous scalar $\sI$, and hence the mapped spatial geometry remains isotropic. 
With the choice of sign in Eq.~\eqref{eq:frw-map} and $\calE>0$, an expanding background has $a'>0$ and hence $j<0$. 

Such use of gauge variables to construct a geometry is inspired by the classical double copy~\cite{RicciDC}. The Kerr-Schild construction organizes the metric perturbation around a null vector~\cite{Monteiro2014}, and the Weyl double copy relates the Weyl spinor to gauge-field spinors~\cite{Luna2019}. However, for a spatially flat FLRW geometry, the Weyl tensor vanishes. 

Here we propose that the field-strength scalar $\sI$ determines the conformal factor $a$ whose derivatives give the Ricci curvature. In our case, Eq.~\eqref{eq:metric-map} would be a sort of analog of a single copy - double copy relation. However, we refrain from claiming that this is a new, genuine single-double copy ansatz, as it is not straightforwardly related to known double copy constructions. We thus take Eq.~\eqref{eq:metric-map} as a gauge correspondence ansatz, which, as we will see below, results in an intriguing connection to FLRW dynamics. 

\subsection{The Friedmann equations}
\label{subsec:dark-initial}

The current equation given in Eq.~\eqref{eq:gauge-current-electric-equation} was obtained by varying the gauge action. On substituting Eq.~\eqref{eq:frw-map},
it becomes
\begin{equation}
 j''=2\Lambda a^2j
 \quad\Longleftrightarrow\quad
 \left(a''-\frac{2\Lambda}{3}a^3\right)'=0,
 \label{eq:de-matching}
\end{equation}
where the cubic term follows from $(a^3)'=3a^2a'$. Denoting the constant of the first integration by $2\alpha$, we find that the conformal-time acceleration $a''$ satisfies
\begin{equation}
 a''=2\alpha+\frac{2\Lambda}{3}a^3.
 \label{eq:de-first-acceleration}
\end{equation}
Multiplying this equation by $2a'$ gives $(a'^2)'=4\alpha a'+(4\Lambda/3)a^3a'=(4\alpha a+\Lambda a^4/3)'$. A second integration introduces the constant $\beta$ and gives
\begin{equation}
 a'^2=4\alpha a+\beta+\frac{\Lambda}{3}a^4.
 \label{eq:de-first-integrals}
\end{equation}
Both integrations follow from the gauge-field equation. To identify the integration constants, we divide Eq.~\eqref{eq:de-first-integrals} by $a^4$ and use $H=a'/a^2$. Then comparison with the background Eq.~\eqref{eq:de-target} associates $4\alpha/a^3$ with matter and $\beta/a^4$ with radiation, giving their densities as
\begin{equation}
 \rho_m=\frac{12\alpha}{\kg a^3},\qquad \rho_r=\frac{3\beta}{\kg a^4}.
 \label{eq:de-effective-fluids}
\end{equation}
One can also identify each pressure from the spatial Einstein equation in Eq.~\eqref{eq:rho-p-geometry}. Substituting 
Eq.~\eqref{eq:de-first-acceleration} and Eq.~\eqref{eq:de-first-integrals} 
into this equation yields
\begin{equation}
 p=\frac{a'^2-2aa''}{\kg a^4}
  =\frac{\beta}{\kg a^4}-\frac{\Lambda}{\kg}.
 \label{eq:correspondence-total-pressure}
\end{equation}
Notice that the first term equals $\rho_r/3$, while the matter terms cancel in $a'^2-2aa''$, giving $p_m=0$. The remaining term is the vacuum pressure, so that
\begin{equation}
 \rho_\Lambda=\frac{\Lambda}{\kg},\qquad p_\Lambda=-\rho_\Lambda.
 \label{eq:de-vacuum-fluid}
\end{equation}
The term $\Lambda a^4/3$ in the first integral therefore contributes a constant to $H^2$. We therefore find that 
\begin{equation}
\begin{split}
 H^2&= \frac{4\alpha}{a^3}+\frac{\beta}{a^4}+\frac{\Lambda}{3}\\
 &=\frac{\kg}{3}(\rho_m+\rho_r+\rho_\Lambda).
\end{split} \label{eq:de-physical-hubble}
\end{equation}
Remarkably, integrating the current equation \eqref{eq:gauge-current-electric-equation} and making the identification \eqref{eq:metric-map} results in the gauge theory producing the $\Lambda$CDM Friedmann equations.

 Differentiating once with respect to $t$ and using both first integrals Eq.~\eqref{eq:de-first-acceleration} and Eq.~\eqref{eq:de-first-integrals} gives the cosmic-time acceleration as
\begin{equation}
 \frac{\ddot a}{a}=\frac{aa''-a'^2}{a^4}
 =-\frac{2\alpha}{a^3}-\frac{\beta}{a^4}+\frac{\Lambda}{3}.
 \label{eq:de-proper-acceleration}
\end{equation}
For the four-dimensional Ricci scalar, substituting Eq.~\eqref{eq:de-first-acceleration} into Eq.~\eqref{eq:flrw-ricci-scalar}
gives
\begin{equation}
 R[g]=\frac{12\alpha}{a^3}+4\Lambda.
 \label{eq:de-physical-ricci}
\end{equation}
Matter and radiation decelerate the expansion when their densities are positive, and positive vacuum energy accelerates it. Radiation drops out of the Ricci scalar because its stress-energy tensor is traceless.

The integration constants also have a gauge-theory interpretation. Using Eq.~\eqref{eq:frw-map}
in the first integral for the momentum in Eq.~\eqref{eq:gauge-momentum-first-integral} gives
\begin{equation}
 p_{\mathcal B}^{(\Lambda)}
 =-\ell^2j'-\frac{2\ell^2\calE\Lambda}{3}a^3
 =2\ell^2\calE\alpha.
 \label{eq:de-source-momentum}
\end{equation}
For the second constant, we substitute 
$\mathcal B'=-\calE a$ and Eq.~\eqref{eq:frw-map}
into the energy first 
integral in Eq.~\eqref{eq:gauge-energy-first-integral}. Using the 
expression for the momentum obtained above, we find
\begin{equation}
 \begin{aligned}
 {\mathcal H}_B^{(\Lambda)}
 &=p_{\mathcal B}^{(\Lambda)}\mathcal B'+\frac{\ell^2}{2}j^2
 -\frac{\ell^2\calE^2\Lambda}{6}a^4\\
 &=\frac{\ell^2\calE^2}{2}
 \left(a'^2-4\alpha a-\frac{\Lambda}{3}a^4\right)
 =\frac{\ell^2\calE^2}{2}\beta.
 \end{aligned}
 \label{eq:de-source-charges}
\end{equation}
We define the rescaled momentum ${\mathcal P}_{B}^{(\Lambda)}\equiv\calE p_{\mathcal B}^{(\Lambda)}$, which has the same mass dimension as the Noether energy density $\mathcal H_B^{(\Lambda)}$. Using Eq.~\eqref{eq:de-effective-fluids}, we find that these two conserved quantities are proportional to $\rho_m a^3$ and $\rho_r a^4$, respectively, with the same proportionality factor, as summarized in Table~\ref{tab:conserved-dictionary}.
\begin{table*}[t]
 \centering
 \caption{Gauge-field Noether charges and density normalizations on the identical field solutions for $\Lambda\geq0$.}
 \label{tab:conserved-dictionary}
 \renewcommand{\arraystretch}{1.35}
 \begin{tabular}{lll}
  \toprule
  Gauge-field charge & Cosmological conserved quantity & Correspondence\\
  \midrule
  Rescaled momentum ${\mathcal P}_{B}^{(\Lambda)}$ & Matter density normalization $\rho_m a^3$ &
  ${\mathcal P}_{B}^{(\Lambda)}=(\kg\ell^2\calE^2/6)\rho_m a^3$\\
  Noether energy density $\mathcal H_B^{(\Lambda)}$ & Radiation density normalization $\rho_r a^4$ &
  $\mathcal H_B^{(\Lambda)}=(\kg\ell^2\calE^2/6)\rho_r a^4$\\
  \bottomrule
 \end{tabular}
\end{table*}

\subsection{Fluid conservation  equation}
\label{subsec:source-law}

The relation between the fluid conservation laws and the current equation can be established before specifying a solution. The geometric relations~\eqref{eq:rho-p-geometry} give $\rho-3p=6a''/(\kg a^3)$, while $\rho=3a'^2/(\kg a^4)$. With Eq.~\eqref{eq:frw-map}
these become
\begin{equation}
 j^2=\frac{\kg\calE^2}{3}a^4\rho,\qquad
 j'=-\frac{\kg\calE}{6}a^3(\rho-3p).
 \label{eq:source-fluid-dictionary}
\end{equation}
For a prescribed constant $\rho_\Lambda=\Lambda/\kg$, the fluid decomposition has $\rho=\rho_m+\rho_r+\rho_\Lambda$ and $p=\rho_r/3-\rho_\Lambda$. Eliminating the two unknown densities gives $\rho_m=\rho-3p-4\rho_\Lambda$ and $\rho_r=3(p+\rho_\Lambda)$. Expressing them in gauge variables gives
\begin{align}
 a^3\rho_m&=-\frac{6j'}{\kg\calE}-\frac{4\Lambda a^3}{\kg},
 \label{eq:component-densities}\\
 a^4\rho_r&=\frac{3(j^2+2\calE a j')}{\kg\calE^2}
             +\frac{3\Lambda a^4}{\kg}.
 \label{eq:de-scaled-radiation}
\end{align}
Differentiating both expressions and using $a'=-j/\calE$, so that $j+\calE a'=0$, we obtain
\begin{align}
 (a^3\rho_m)'&=-\frac{6}{\kg\calE}\bigl(j''-2\Lambda a^2j\bigr),
 \label{eq:matter-conservation-derivative}\\
 (a^4\rho_r)'&=\frac{6a}{\kg\calE}\bigl(j''-2\Lambda a^2j\bigr).
 \label{eq:radiation-conservation-derivative}
\end{align}
Notice that the two derivatives are proportional to the same combination. For $a>0$, matter and radiation are separately conserved if and only if $j''=2\Lambda a^2j$. Eq.~\eqref{eq:de-matching} enforces this condition on the identical field solutions. A constant vacuum density satisfies $\rho_\Lambda'=0$ independently.

Setting $\Lambda=0$ and differentiating $j=-\calE a'$ twice expresses the matter-radiation conservation condition as
\begin{equation}
 j''=0\quad\Longleftrightarrow\quad a'''=0.
\label{eq:closure-equivalence}
\end{equation}
For a general current at $\Lambda=0$, retaining the decomposition into matter and radiation puts the balance equations in the form
\begin{equation}
 \begin{aligned}
 \rho_m'+3\HH\rho_m&=-\frac{6j''}{\kg\calE a^3} ,\\
 \rho_r'+4\HH\rho_r&=+\frac{6j''}{\kg\calE a^3}.
 \end{aligned}
 \label{eq:effective-exchange}
\end{equation}
These right-hand sides sum to zero, as required by conservation of the total effective stress-energy tensor~\cite{MalikFluids}. On the matter-radiation solutions, $j''=0$ and both exchange terms vanish. The two integrals of $a'''=0$ read
\begin{equation}
 a''=2\alpha,\qquad a'^2=4\alpha a+\beta.
 \label{eq:first-integrals}
\end{equation}
Dividing the second equation by $a^4$ puts the Friedmann equation for matter and radiation in the form
\begin{equation}
 H^2=\frac{4\alpha}{a^3}+\frac{\beta}{a^4}
 =\frac{\kg}{3}(\rho_m+\rho_r).
 \label{eq:friedmann-recovered}
\end{equation}
Conversely, $a''=-j'/\calE$ and $a'^2=j^2/\calE^2$ express the two integration constants in gauge variables as
\begin{equation}
 \alpha=-\frac{j'}{2\calE},\qquad
 \beta=\frac{j^2+2\calE a j'}{\calE^2}.
 \label{eq:current-integration-constants}
\end{equation}
In this limit the reduced source-field Lagrangian is $L_B=\ell^2(\mathcal B'')^2/2$. Its conserved generalized momentum reduces to
\begin{equation}
 p_{\mathcal B}=-\frac{\dd}{\dd\eta}
 \left(\frac{\partial L_B}{\partial\mathcal B''}\right)
 =-\ell^2\mathcal B'''=-\ell^2j'.
 \label{eq:source-momentum}
\end{equation}
Using $j'=-2\calE\alpha$ yields $p_{\mathcal B}=2\ell^2\calE\alpha$. The Noether energy density associated with conformal-time translations is
\begin{equation}
 \begin{aligned}
 {\mathcal H}_B
 &=p_{\mathcal B}\mathcal B'+\frac{\partial L_B}{\partial\mathcal B''}\mathcal B''-L_B\\
 &=\frac{\ell^2}{2}\mathcal B''^2-\ell^2\mathcal B'\mathcal B'''.
 \end{aligned}
 \label{eq:source-charges}
\end{equation}
Substituting $\mathcal B'=-\calE a$ and $\mathcal B''=j$ expresses this energy in terms of $\beta$ as
\begin{equation}
 {\mathcal H}_B=\frac{\ell^2}{2}\bigl(j^2+2\calE a j'\bigr)
 =\frac{\ell^2\calE^2}{2}\beta.
 \label{eq:source-energy-radiation}
\end{equation}
Using $j=-\calE a'$ in the derivatives of both charges gives
\begin{equation}
p_{\mathcal B}'=-\ell^2j''=0,\qquad {\mathcal{H}}_B'=\ell^2\calE a j''=0.
 \label{eq:source-charge-conservation}
\end{equation}
Thus, at $\Lambda=0$, the rescaled momentum in Table~\ref{tab:conserved-dictionary} is ${\mathcal P}_B^{(0)}=\calE p_{\mathcal B}$. It is worth noting that the proportionality factors relating the two charges to $\rho_m a^3$ and $\rho_r a^4$ are the same as for $\Lambda>0$.

Nonnegative matter and radiation densities require $\alpha,\beta\ge0$. Evaluating Eq.~\eqref{eq:current-integration-constants} at a reference time, the first inequality gives $j_0'\le0$ and the second gives $j_0^2+2\calE a_0j_0'\ge0$. Their common range is
\begin{equation}
 -\frac{j_0^2}{2\calE a_0}\le j'_0\le0 ,\qquad a_0>0.
 \label{eq:positivity}
\end{equation}
These initial conditions select cosmological solutions with $\mathcal H_B\ge0$. The canonical energy of the homogeneous higher-derivative theory contains the linear term $p_{\mathcal B}\mathcal B'$ and is unbounded below on its full phase space~\cite{Woodard}.

\subsection{Initial data and expanding solution}
\label{subsec:initial}

On the identical-field solution, we specify the scale factor $a_0>0$ and the matter and radiation densities $\rho_{m0},\rho_{r0}\ge0$ at a reference time $\eta_0$, and fix $\Lambda\ge0$. Eq.~\eqref{eq:de-first-integrals} fixes the magnitude of the initial expansion rate. The positive root for an expanding solution in Eq.~\eqref{eq:de-physical-hubble} gives
\begin{equation}
 H_0=\sqrt{\frac{\kg}{3}(\rho_{m0}+\rho_{r0})+\frac{\Lambda}{3}}.
 \label{eq:de-initial-expansion}
\end{equation}
Since $a'_0=a_0^2H_0$, the initial current $j_0=-\calE a'_0$ depends on all three contributions to the expansion rate. Its derivative follows from $j'_0=-\calE a''_0$ and Eq.~\eqref{eq:de-first-acceleration}. Only matter and vacuum energy enter $j'_0$ because the radiation stress tensor is traceless. The initial electric fields are $E_{A0}=E_{B0}=\calE a_0$, and the current data are
\begin{equation}
 \begin{aligned}
 j_0&=-\calE a_0^2H_0,\\
 j'_0&=-\frac{\kg\calE a_0^3}{6}\rho_{m0}
       -\frac{2\calE\Lambda a_0^3}{3}.
 \end{aligned}
 \label{eq:de-initial-data}
\end{equation}
Evaluating the conserved density combinations at $a_0$ fixes the two integration constants to be
\begin{equation}
 \alpha=\frac{\kg}{12}\rho_{m0}a_0^3,\qquad
 \beta=\frac{\kg}{3}\rho_{r0}a_0^4.
 \label{eq:de-initial-constants}
\end{equation}
Along the solution selected by these data, the densities evolve according to
\begin{equation}
 \rho_m=\rho_{m0}\left(\frac{a_0}{a}\right)^3,\qquad
 \rho_r=\rho_{r0}\left(\frac{a_0}{a}\right)^4.
 \label{eq:recovered-density-scalings}
\end{equation}
Setting \(\Lambda=0\), according to Eq.~\eqref{eq:de-initial-constants}, the initial current derivative in Eq.~\eqref{eq:de-initial-data} simplifies to \(j'_0=-2\mathcal{E}\alpha\).
Here we denote $\Delta\eta=\eta-\eta_0$, $\Delta t=t-t_0$, and $v_0=a'_0=-j_0/\calE$. The current equation $j''=0$ gives $j(\eta)=j_0+j'_0\Delta\eta$. Integrating $E_A'=-j$
yields
\begin{equation}
 E_A(\eta)=E_{A0}-j_0\Delta\eta-\tfrac12 j'_0(\Delta\eta)^2 .
 \label{eq:exact-electric-background}
\end{equation}
Dividing Eq.~\eqref{eq:exact-electric-background} by $\calE$ and using the initial data in Eq.~\eqref{eq:de-initial-data} gives
\begin{equation}
 a(\eta)=a_0+v_0\Delta\eta+\alpha(\Delta\eta)^2 .
 \label{eq:exact-background}
\end{equation}
The initial Friedmann constraint fixes $v_0^2=4\alpha a_0+\beta$. Note that the time measured by a comoving observer satisfies $\dd t=a\,\dd\eta$. Then termwise integration of Eq.~\eqref{eq:exact-background} yields
\begin{equation}
 \Delta t= a_0\Delta\eta
        +\frac{v_0}{2}(\Delta\eta)^2+\frac{\alpha}{3}(\Delta\eta)^3 .
 \label{eq:cosmic-time-exact}
\end{equation}

If at least one density is positive, we can use the freedom to shift the conformal-time origin and choose $\eta_0=2a_0/(v_0+\sqrt{\beta})$. Using the constraint $v_0^2=4\alpha a_0+\beta$ and denoting the corresponding cosmic-time integration constant by $t_{\mathrm B}$, we obtain for $\eta>0$
\begin{equation}
 \begin{aligned}
 a(\eta)&=\sqrt{\beta}\,\eta+\alpha\eta^2,\\
 t-t_{\mathrm B}&=\tfrac12\sqrt{\beta}\,\eta^2+\tfrac13\alpha\eta^3,\\
 j(\eta)&=-\calE(\sqrt{\beta}+2\alpha\eta).
 \end{aligned}
 \label{eq:bang-origin}
\end{equation}
For $\beta>0$, the linear term describes the early radiation era. If $\alpha>0$ as well, the quadratic term dominates at late times~\cite{FaraoniFluids}. In the same limit Eq.~\eqref{eq:de-proper-acceleration} becomes
\begin{equation}
 \frac{\ddot a}{a}
  =-\frac{2\alpha}{a^3}-\frac{\beta}{a^4}
  =-\frac{\kg}{6}(\rho_m+2\rho_r).
 \label{eq:acceleration}
\end{equation}
The positive radiation pressure doubles the weight of radiation relative to matter in $\rho+3p$. Normalizing the acceleration by $H^2=4\alpha/a^3+\beta/a^4$ expresses the deceleration parameter as
\begin{equation}
 q_{\rm dec}=-\frac{\ddot a}{aH^2}
 =\frac{2\alpha a+\beta}{4\alpha a+\beta}.
 \label{eq:deceleration-equality}
\end{equation}
The radiation and matter limits give $q_{\rm dec}=1$ and $1/2$, respectively. When $\alpha,\beta>0$, equality of the two contributions to $H^2$ requires $4\alpha/a^3=\beta/a^4$, hence $a_{\rm eq}=\beta/(4\alpha)$. The Ricci scalar supplies a geometric check. Using $a''=2\alpha$ gives
\begin{equation}
 R[g]=\frac{6a''}{a^3}=\frac{12\alpha}{a^3}=\kg\rho_m .
 \label{eq:ricci-trace-check}
\end{equation}
Radiation has a traceless stress tensor in four dimensions, so it contributes to $H$ and $q_{\rm dec}$ while dropping out of this trace. If $\alpha=\beta=\Lambda=0$, the Friedmann constraint sets $a'=0$, hence $j=0$ and $E_A=E_B=\calE a_0$. The metric in this static limit is
\begin{equation}
 g_{\mu\nu}=a_0^2\eta_{\mu\nu}.
 \label{eq:static-limit}
\end{equation}

Here we distinguish several cases:

\paragraph{Pure matter} ($\beta=\Lambda=0$, $\alpha>0$).
In this case $a'=2\sqrt{\alpha a}$. The differential relations to integrate from a specified $a_0$ in conformal and cosmic time are
\begin{equation}
 \frac{\dd\sqrt a}{\dd\eta}=\sqrt\alpha,\qquad
 \frac{\dd a^{3/2}}{\dd t}=3\sqrt\alpha .
 \label{eq:dust-integrating-variables}
\end{equation}
The second relation uses $\dot a=a'/a$. Integrating the two equations gives
\begin{equation}
 \begin{aligned}
 a(\eta)&=\bigl(\sqrt{a_0}+\sqrt{\alpha}\,\Delta\eta\bigr)^2,\\
 a(t)&=\bigl(a_0^{3/2}+3\sqrt{\alpha}\,\Delta t\bigr)^{2/3}.
 \end{aligned}
 \label{eq:de-limit-matter}
\end{equation}
With the origin of Eq.~\eqref{eq:bang-origin}, the same solution takes the form
\begin{equation}
 a(\eta)=\alpha\eta^2,\qquad
 a(t)=(9\alpha)^{1/3}(t-t_{\rm B})^{2/3}.
 \label{eq:pure-matter}
\end{equation}
The electromagnetic current is $j=-2\calE\sqrt{\alpha a}=-2\calE\alpha\eta$. Its constant slope $j'=-2\calE\alpha$ encodes the nonzero rest mass of matter per unit comoving volume. On the gravity side $p=0$, $\rho_m=12\alpha/(\kg a^3)$, and $R=\kg\rho_m$.

\paragraph{Pure radiation ($\alpha=\Lambda=0$, $\beta>0$)}
The first integral gives $a'=\sqrt\beta$. The current $j=-\calE\sqrt\beta$ is constant, with $j'=0$. In cosmic time, $\dd(a^2)/\dd t=2a'=2\sqrt\beta$. Integration in each time coordinate gives
\begin{equation}
 \begin{aligned}
 a(\eta)&=a_0+\sqrt{\beta}\,\Delta\eta,\\
 a(t)&=\bigl(a_0^2+2\sqrt{\beta}\,\Delta t\bigr)^{1/2}.
 \end{aligned}
 \label{eq:de-limit-radiation}
\end{equation}
With the time origin chosen in Eq.~\eqref{eq:bang-origin}, we have $\eta_0=a_0/\sqrt{\beta}$ and $t_{\rm B}=t_0-a_0^2/(2\sqrt{\beta})$. The solution then becomes
\begin{equation}
 a(\eta)=\sqrt\beta\,\eta,\qquad
 a(t)=(4\beta)^{1/4}(t-t_{\rm B})^{1/2}.
 \label{eq:pure-radiation}
\end{equation}
The squared current $j^2=\calE^2\beta$ fixes the radiation density normalization. Its pressure $p_r=\rho_r/3$ and density $\rho_r=3\beta/(\kg a^4)$ give $R=0$.

\paragraph{Pure vacuum energy ($\alpha=\beta=0$, $\Lambda>0$)}
Let $H_\Lambda=\sqrt{\Lambda/3}$. The first integral becomes $a'=H_\Lambda a^2$. Integrating $(1/a)'=-H_\Lambda$ gives
\begin{equation}
 a(\eta)=\frac{a_0}{1-H_\Lambda a_0\Delta\eta}.
 \label{eq:de-pure-dS-conformal}
\end{equation}
The positive scale factor has conformal-time domain $\eta<\eta_\infty=\eta_0+1/(H_\Lambda a_0)$. Integrating $\dd t=a\,\dd\eta$ gives $H_\Lambda\Delta t=-\ln(1-H_\Lambda a_0\Delta\eta)$ and hence
\begin{equation}
 a(t)=a_0 e^{H_\Lambda\Delta t}.
 \label{eq:de-pure-dS}
\end{equation}
The finite future endpoint $\eta_\infty$ thus lies at infinite cosmic proper time~\cite{deSitterReview}. The gauge current is $j=-\calE H_\Lambda a^2$, and the corresponding geometry is de Sitter spacetime with $\rho_\Lambda=-p_\Lambda=\Lambda/\kg$ and $R=4\Lambda$.

\paragraph{Radiation and vacuum energy ($\alpha=0$, $\beta>0$, $\Lambda>0$)}
The expanding solution satisfies $a'=\sqrt{\beta+H_\Lambda^2a^4}$. Since $\dd(a^2)/\dd t=2a'$, the choice $y=a^2$ puts the Friedmann equation in the separable form
\begin{equation}
 \dot y=2\sqrt{\beta+H_\Lambda^2y^2},\qquad y(t_0)=a_0^2.
 \label{eq:radiation-lambda-ode}
\end{equation}
Integrating with $y=(\sqrt\beta/H_\Lambda)\sinh u$ gives
\begin{equation}
 \operatorname{arsinh}\frac{H_\Lambda a^2}{\sqrt\beta}
 -\operatorname{arsinh}\frac{H_\Lambda a_0^2}{\sqrt\beta}
 =2H_\Lambda\Delta t .
 \label{eq:radiation-lambda-integral}
\end{equation}
Solving for $a^2$ and using the addition formula for the hyperbolic sine yields
\begin{equation}
 \begin{aligned}
 a(t)^2&=a_0^2\cosh(2H_\Lambda\Delta t)
 +\frac{\sqrt{\beta+H_\Lambda^2a_0^4}}{H_\Lambda}
                    \sinh(2H_\Lambda\Delta t).
 \end{aligned}
 \label{eq:de-limit-radiation-lambda}
\end{equation}
The first integral fixes $j=-\calE a'$. Differentiating $a'^2=\beta+H_\Lambda^2a^4$ gives $a''=2H_\Lambda^2a^3$. The corresponding current and its derivative are
\begin{equation}
 j=-\calE\sqrt{\beta+H_\Lambda^2a^4},\qquad
 j'=-2\calE H_\Lambda^2a^3 .
 \label{eq:radiation-lambda-current}
\end{equation}
The total density and pressure are
\begin{equation}
 \rho=\frac{3\beta}{\kg a^4}+\frac{\Lambda}{\kg},\qquad
 p=\frac{\beta}{\kg a^4}-\frac{\Lambda}{\kg}.
 \label{eq:radiation-lambda-fluid}
\end{equation}
Radiation contributes no trace, so $R=4\Lambda$ throughout the two-component evolution. The acceleration law $\ddot a/a=H_\Lambda^2-\beta/a^4$ puts the transition from deceleration to acceleration at $a^4=3\beta/\Lambda$, where $\rho_r=\rho_\Lambda$.

Taking the lower endpoint in Eq.~\eqref{eq:radiation-lambda-integral} at $a=0$, with cosmic time $t_{\rm B}$, gives $a^2=(\sqrt\beta/H_\Lambda)\sinh[2H_\Lambda(t-t_{\rm B})]$. Expanding the hyperbolic sine near $t_{\rm B}$ gives $a\propto(t-t_{\rm B})^{1/2}$, whereas at late times $a\propto e^{H_\Lambda t}$. At fixed $a_0$ and $\Delta t$, Eq.~\eqref{eq:de-limit-radiation-lambda} gives Eq.~\eqref{eq:de-limit-radiation} as $H_\Lambda\to0$ and Eq.~\eqref{eq:de-pure-dS} as $\beta\to0$.

\section{Non-identical fields and exotic matter}
\label{sec:general-frw}

We denote by $c_B$ the dimensionless coefficient multiplying the Maxwell term $-\mathcal F_{\mu\nu}\mathcal F^{\mu\nu}/4$ for the source field $B_\mu$. With the standard normalization $c_B=1$, the map $a=E_A/\mathcal E$ proposed in Sec.~\ref{subsec:maxwell} takes homogeneous solutions with $E_A=E_B>0$ to spatially flat $\Lambda$CDM backgrounds, as shown in Sec.~\ref{subsec:dark-initial}. In this section, we investigate the non-identical field solutions and show that exotic matter components emerge. We first vary the initial electric-field difference while holding the action fixed. We then vary the source Maxwell coefficient to determine how these two changes enter the background expansion.

\subsection{The exotic component}
\label{subsec:dark-mismatch}

Here we also take $c_B=1$. The difference potential $A_\mu^{(0)}=A_\mu-B_\mu$ obeys the free Maxwell equation $\partial_\nu F^{(0)\mu\nu}=0$ and decouples from the source sector. For collinear, spatially homogeneous electric fields, the current determines both rates of change through
\begin{equation}
 E_A'=E_B'=-j.
 \label{eq:mismatch-electric-rates}
\end{equation}
By Eq.~\eqref{eq:mismatch-electric-rates}, the dimensionless electric-field difference retains its initial value,
\begin{equation}
 \delta\equiv\frac{E_A-E_B}{\calE}=-\frac{\mathcal C'}{\calE},
 \qquad \delta'=0.
 \label{eq:de-constant-mismatch}
\end{equation}
The quartic self-interaction of the source field depends on the dimensionless invariant
\begin{equation}
 I_B\equiv-\frac{\FF_{\mu\nu}\FF^{\mu\nu}}{2\calE^2}.
 \label{eq:de-source-amplitude}
\end{equation}
Since $a=E_A/\calE$, Eq.~\eqref{eq:de-constant-mismatch} gives $E_B/\calE=a-\delta$. For these homogeneous purely electric fields, $I_B=E_B^2/\calE^2=(a-\delta)^2$. Using $j=-\calE a'$, we can write the current equation equivalently in terms of the scale factor,
\begin{equation}
 j''=2\Lambda(a-\delta)^2j
 \quad\Longleftrightarrow\quad
 a'''=2\Lambda(a-\delta)^2a'.
 \label{eq:mismatch-current-scale}
\end{equation}
Since $\delta$ is constant, one integration in conformal time gives
\begin{equation}
 a''=2\alpha_B+\frac{2\Lambda}{3}(a-\delta)^3.
 \label{eq:mismatch-second-order}
\end{equation}
With $\alpha_B$ and $\beta_B$ denoting the two integration constants, multiplication by $2a'$ and a second integration give
\begin{equation}
 a'^2=4\alpha_B(a-\delta)+\beta_B+\frac{\Lambda}{3}(a-\delta)^4.
 \label{eq:de-shifted-integrals}
\end{equation}
The additional scalings follow by expanding the quartic interaction $(a-\delta)^4$ in powers of the scale factor,
\begin{equation}
 (a-\delta)^4=a^4-4\delta a^3+6\delta^2a^2-4\delta^3a+\delta^4.
 \label{eq:offset-binomial}
\end{equation}
Collecting the terms linear and constant in $a$, we denote their coefficients by $4\alpha_{\mathrm{eff}}$ and $\beta_{\mathrm{eff}}$, respectively. They are
\begin{equation}
 \begin{aligned}
 \alpha_{\mathrm{eff}}&\equiv\alpha_B-\frac{\Lambda\delta^3}{3},\\
 \beta_{\mathrm{eff}}&\equiv\beta_B-4\alpha_B\delta+\frac{\Lambda\delta^4}{3}.
 \end{aligned}
 \label{eq:de-shifted-constants}
\end{equation}
Using $H^2=a'^2/a^4$, Eq.~\eqref{eq:de-shifted-integrals} gives
\begin{equation}
 H^2=\frac{4\alpha_{\mathrm{eff}}}{a^3}
     +\frac{\beta_{\mathrm{eff}}}{a^4}+\frac{\Lambda}{3}
     -\frac{4\Lambda\delta}{3a}+\frac{2\Lambda\delta^2}{a^2}.
 \label{eq:de-mismatch-friedmann}
\end{equation}
For $\Lambda>0$ and $\delta\neq0$, the expansion includes two additional components. The Friedmann equation for an FLRW universe with spatial curvature $k=-1,0,1$ picks up a contribution that goes as $-k/a^2$~\cite{FaraoniFluids}. In Eq.~\eqref{eq:de-mismatch-friedmann}, the $a^{-2}$ term resembles an open universe with an `induced' negative spatial curvature $k=-2\Lambda\delta^2$. 

The continuity equation for a separately conserved component with constant $w_i$ gives $\rho_i\propto a^{-3(1+w_i)}$~\cite{FriemanDE}. The density and pressure of the $a^{-1}$ component are
\begin{equation}
 \rho_X=-\frac{4\Lambda\delta}{\kg a},\quad
 p_X=-\frac23\rho_X,\quad w_X=-\frac23.
 \label{eq:de-extra-fluids}
\end{equation}
The $a^{-2}$ term gives
\begin{equation}
 \rho_Y=\frac{6\Lambda\delta^2}{\kg a^2},\quad
 p_Y=-\frac13\rho_Y,\quad w_Y=-\frac13.
 \label{eq:mismatch-extra-y}
\end{equation}
For $\Lambda>0$, the component $Y$ has positive density and the sign of $\rho_X$ is opposite to that of $\delta$. Positive densities for both components require $\delta<0$, so the primary electric field is weaker than the source field. At $c_B=1$ and $\Lambda>0$, a single nonzero initial offset fixes both amplitudes, with $\rho_X/\rho_Y=-2a/(3\delta)$. When $\Lambda=0$, both terms vanish and the offset shifts the radiation integration constant to $\beta_{\mathrm{eff}}=\beta_B-4\alpha_B\delta$. For a nonstatic universe with $\Lambda>0$, requiring only matter, radiation, and constant dark energy throughout an interval sets the coefficients of both independent powers to zero, which requires $\delta=0$.

\subsection{The general action}
\label{subsec:general-action}

Allowing the source Maxwell coefficient in Eq.~\eqref{eq:de-complete-action} to differ from unity, we write $c_B=1+\varepsilon$. The two-field action becomes
\begin{equation}
\begin{aligned}
 &S_{\varepsilon,\Lambda}[A,B]=\int\dd^4x\Bigl[
 -\frac14F_{\mu\nu}F^{\mu\nu}+A_\mu J^\mu[B]\\
 &\quad -\frac{1+\varepsilon}{4}\FF_{\mu\nu}\FF^{\mu\nu}
 +\frac{\ell^2}{2}J_\mu[B]J^\mu[B]
 +\frac{\ell^2\Lambda}{24\calE^2}(\FF_{\mu\nu}\FF^{\mu\nu})^2\Bigr].
\end{aligned}
\label{eq:general-two-field-action}
\end{equation}
For general $c_B$, we use the difference potential $A_\mu^{(0)}=A_\mu-B_\mu$ introduced in the diagonal form of the action in Eq.~\eqref{eq:de-diagonal-action}. Replacing the unit coefficient of the source-field Maxwell term by $1+\varepsilon$ adds a term that depends only on $B_\mu$,
\begin{equation}
 S_{\varepsilon,\Lambda}[A,B]
 =S_\Lambda[A,B]
 -\frac{\varepsilon}{4}\int\dd^4x\,\FF_{\mu\nu}\FF^{\mu\nu}.
 \label{eq:general-diagonal-action}
\end{equation}
Variation with respect to $A_\mu^{(0)}$ at fixed $B_\mu$ gives the source-free Maxwell equation
\begin{equation}
 \partial_\nu F^{(0)\mu\nu}=0.
 \label{eq:general-free-difference}
\end{equation}
Varying $B_\mu$ at fixed $A_\mu^{(0)}$ gives the source-field equation
\begin{equation}
 \Box J^\mu+\frac{\varepsilon}{\ell^2}J^\mu
 +\partial_\nu\!\left(\frac{2\Lambda}{3}I_B\FF^{\mu\nu}\right)=0.
 \label{eq:general-covariant-equations}
\end{equation}
The term proportional to $\varepsilon J^\mu$ comes from the additional Maxwell term in Eq.~\eqref{eq:general-diagonal-action}.

For homogeneous electric fields, Eq.~\eqref{eq:general-free-difference} implies that the dimensionless field difference $\delta$ defined in Eq.~\eqref{eq:de-constant-mismatch} remains constant for arbitrary $c_B$. The two electric fields are
\begin{equation}
 \mathbf E_A=\calE a\,\hat{\mathbf z},\qquad
 \mathbf E_B=\calE(a-\delta)\,\hat{\mathbf z}.
 \label{eq:general-electromagnetic-fields}
\end{equation}
The current is $J^\mu=(0,0,0,-\calE a')$. The coefficient $\varepsilon$ is a parameter of the action, whereas $\delta$ specifies initial data for the free difference field. In the homogeneous gauge the potential difference $\mathcal C=\mathcal A-\mathcal B$ satisfies $\mathcal C'=-\calE \delta$ and evolves linearly when $\delta\neq0$. Its electric-field difference is gauge invariant. If alignment in the same direction is required throughout the evolution, the solution must satisfy $a-\delta>0$. Substitution into the source equation yields
\begin{equation}
 j''=\left[\frac{\varepsilon}{\ell^2}+2\Lambda(a-\delta)^2\right]j.
\label{eq:general-current-evolution}
\end{equation}
For $\Lambda=0$, Eq.~\eqref{eq:general-current-evolution} reduces to $j''=(c_B-1)j/\ell^2$. Under the homogeneous map $j=-\calE a'$, separate conservation of matter and radiation requires $j''=0$ by Eq.~\eqref{eq:closure-equivalence}. For $j\not\equiv0$, this requirement fixes $c_B=1$ at the normalization of Eq.~\eqref{eq:source-potential}. Charge conservation, $\partial_\mu J^\mu=0$, holds for every $c_B$ by the definition of the current.

Writing $j=-\calE a'$ puts the scale-factor equation in the form
\begin{equation}
 a'''=\left[\frac{\varepsilon}{\ell^2}+2\Lambda(a-\delta)^2\right]a'.
\label{eq:general-scale-evolution}
\end{equation}
Since $\delta$ is constant, integrating Eq.~\eqref{eq:general-scale-evolution} once in conformal time gives
\begin{equation}
 a''=2\alpha_B+\frac{\varepsilon}{\ell^2}(a-\delta)
      +\frac{2\Lambda}{3}(a-\delta)^3.
\label{eq:general-source-second-order}
\end{equation}
Multiplying by $2a'$ and integrating once more gives
\begin{equation}
 a'^2=4\alpha_B(a-\delta)+\beta_B
      +\frac{\varepsilon}{\ell^2}(a-\delta)^2
      +\frac{\Lambda}{3}(a-\delta)^4.
\label{eq:general-first-integrals}
\end{equation}
The constants $\alpha_B$ and $\beta_B$ have a gauge-theory interpretation. From Eq.~\eqref{eq:general-diagonal-action}, the homogeneous source-field Lagrangian per unit volume is
\begin{equation}
 L_B=\frac{\ell^2}{2}\mathcal B''{}^2
     +\frac{\varepsilon}{2}\mathcal B'{}^2
     +\frac{\ell^2\Lambda}{6\calE^2}\mathcal B'{}^4.
\label{eq:general-source-lagrangian}
\end{equation}
A constant shift of $\mathcal B$ and translation in conformal time leave $L_B$ invariant. Substituting $\mathcal B'=-\calE(a-\delta)$ and $j=-\calE a'$ into the generalized momentum and energy density, and using the first integration constant in the energy, gives
\begin{equation}
 \begin{aligned}
 \frac{p_{\mathcal B}}{\ell^2\calE}
 &=a''-\frac{\varepsilon}{\ell^2}(a-\delta)  -\frac{2\Lambda}{3}(a-\delta)^3,\\
 \frac{\mathcal H_B}{\ell^2\calE^2}
 &=\frac12 a'^2-2\alpha_B(a-\delta)-\frac{\varepsilon}{2\ell^2}(a-\delta)^2
   -\frac{\Lambda}{6}(a-\delta)^4 .
 \end{aligned}
 \label{eq:general-source-charge-evaluation}
\end{equation}
Equations~\eqref{eq:general-source-second-order} and~\eqref{eq:general-first-integrals} eliminate the derivatives, leaving
\begin{equation}
 p_{\mathcal B}=2\ell^2\calE\alpha_B,\qquad
 \mathcal H_B=\frac{\ell^2\calE^2}{2}\beta_B.
\label{eq:general-source-charges}
\end{equation}
The free difference sector carries a conserved energy density $H_C=\calE^2\delta^2/2$ in the auxiliary spacetime. The effective fluid densities on the gravitational side are defined by the FLRW Einstein equation for $H^2$.

Expanding Eq.~\eqref{eq:general-first-integrals} in powers of $a$ gives the radiation normalization from the constant term and the matter normalization from the linear term. In the notation of the Friedmann equation, these are
\begin{equation}
\begin{aligned}
 \alpha_{\mathrm{eff}}&=\alpha_B-\frac{\varepsilon \delta}{2\ell^2}-\frac{\Lambda \delta^3}{3},\\
 \beta_{\mathrm{eff}}&=\beta_B-4\alpha_B\delta+\frac{\varepsilon \delta^2}{\ell^2}+\frac{\Lambda \delta^4}{3}.
\end{aligned}
\label{eq:general-density-constants}
\end{equation}
The cubic term comes from $-4\delta a^3$ in Eq.~\eqref{eq:offset-binomial}. The quadratic term receives contributions from both $6\delta^2a^2$ in the quartic interaction and $(\varepsilon/\ell^2)(a-\delta)^2$ in the first integral. The two coefficients are
\begin{equation}
 u_1=-\frac{4\Lambda \delta}{3},\qquad
 u_2=\frac{\varepsilon}{\ell^2}+2\Lambda \delta^2.
\label{eq:general-extra-coefficients}
\end{equation}
After division by $a^4$, the Friedmann equation reads
\begin{equation}
 H^2=\frac{\beta_{\mathrm{eff}}}{a^4}
     +\frac{4\alpha_{\mathrm{eff}}}{a^3}
     +\frac{u_2}{a^2}+\frac{u_1}{a}+\frac{\Lambda}{3}.
\label{eq:general-friedmann}
\end{equation}
In difference from the previous section, the inclusion of $\varepsilon$ allows for the possibility that the $a^{-2}$ coefficient $u_2$ be negative. A negative $u_2$ mimics a positive spatial curvature contribution $-k/a^2$.

Comparing term by term with $H^2=\kg\rho/3$ identifies the effective fluids. For radiation and pressureless matter, the $a^{-4}$ and $a^{-3}$ terms give
\begin{equation}
\begin{aligned}
 \rho_r&=\frac{3\beta_{\mathrm{eff}}}{\kg a^4}, &p_r&=\tfrac13\rho_r,\\
 \rho_m&=\frac{12\alpha_{\mathrm{eff}}}{\kg a^3}, &p_m&=0.
\end{aligned}
\label{eq:general-five-fluids}
\end{equation}
The $a^{-1}$ and $a^{-2}$ terms correspond to the components $X$ and $Y$ identified in Eqs.~\eqref{eq:de-extra-fluids} and~\eqref{eq:mismatch-extra-y}, respectively. At fixed $\Lambda$ and $\delta$, changing $c_B$ from unity to $1+\varepsilon$ leaves the coefficient $u_1$ of the $a^{-1}$ term unchanged and shifts the coefficient $u_2$ of the $a^{-2}$ term by $\varepsilon/\ell^2$. The constant term gives $\rho_\Lambda=\Lambda/\kg$ and $p_\Lambda=-\rho_\Lambda$. Each component satisfies $\dot{\rho}_i+3H(\rho_i+p_i)=0$.

The two additional components have different effects on the acceleration. For the component $Y$, the equation of state gives $\rho_Y+3p_Y=0$, so the $u_2/a^2$ term contributes to $H^2$ but drops out of $\ddot a/a$. For the component $X$, one has $\rho_X+3p_X=-\rho_X$, so a positive $\rho_X$ contributes to accelerated expansion. When a positive $Y$ or $X$ component dominates, the corresponding expansion laws are $a\propto t$ and $a\propto t^2$, respectively, up to a shift of the cosmic-time origin.

At fixed $\ell$ and $\calE$, the five density coefficients across the family of actions and solutions are determined by $(\Lambda,\varepsilon,\delta,\alpha_B,\beta_B)$. For $\Lambda>0$ the inverse of Eq.~\eqref{eq:general-extra-coefficients} is
\begin{equation}
 \delta=-\frac{3u_1}{4\Lambda},\qquad
 \varepsilon=\ell^2\left(u_2-2\Lambda \delta^2\right).
\label{eq:general-inverse-parameters}
\end{equation}
Eq.~\eqref{eq:general-density-constants} then fixes $\alpha_B$ and $\beta_B$. Thus, the five coefficients can be chosen independently across the family of actions. In a fixed action $\Lambda$ and $\varepsilon$ are specified, and the remaining background parameters are $\delta,\alpha_B,\beta_B$.

At fixed couplings, eliminating the initial offset $\delta$ gives
\begin{equation}
 u_2=\frac{\varepsilon}{\ell^2}+\frac{9u_1^2}{8\Lambda},\qquad \Lambda>0.
 \label{eq:fixed-action-extra-coefficients}
\end{equation}
A specified $u_1$ now fixes $u_2$. For $\Lambda>0$, setting $\delta=0$ leaves only the curvature-like term $u_2=\varepsilon/\ell^2$. With $\delta\ne0$, the choice $\varepsilon=-2\ell^2\Lambda \delta^2$ removes $Y$ while retaining $X$.

As a limiting case, omitting the source Maxwell term ($c_B=0$) at $\Lambda=0$ gives $\ell^2j''+j=0$. Integrating the background equation and writing the effective matter and radiation constants as $\alpha$ and $\beta$ gives the total density as
\begin{equation}
 \rho=\frac{12\alpha}{\kappa_{\mathrm g}a^3}
 +\frac{3\beta}{\kappa_{\mathrm g}a^4}
 -\frac{3}{\kappa_{\mathrm g}\ell^2a^2}.
 \label{eq:uncancelled-maxwell-density}
\end{equation}
The negative $a^{-2}$ term behaves as an effective component with $w=-1/3$ in the spatially flat Friedmann equation. It measures the change in $H^2$ generated by the altered gauge equations relative to the matter and radiation contributions.

For $\Lambda>0$, the distinct powers of $a$ are linearly independent over any nonstatic interval. Requiring only matter, radiation, and a constant vacuum energy therefore sets $u_1=u_2=0$. By Eq.~\eqref{eq:general-extra-coefficients} and $c_B=1+\varepsilon$, this selects
\begin{equation}
 \delta=0,\quad \varepsilon=0\quad\Longleftrightarrow\quad E_A=E_B,\quad c_B=1.
\label{eq:general-lcdm-limit}
\end{equation}
In this case $\alpha_{\mathrm{eff}}=\alpha_B$ and $\beta_{\mathrm{eff}}=\beta_B$. The action and the first integral reduce to Eqs.~\eqref{eq:de-matched-action} and~\eqref{eq:de-first-integrals}, respectively. The two gauge fields can be chosen identical by a gauge transformation. Within this family, standard $\Lambda$CDM requires both the action parameter $\varepsilon=0$ and the initial condition $\delta=0$.

\section{Conclusion}
\label{sec:conclusions}

In this work, we have shown that a theory of two Abelian gauge fields can reproduce the background dynamics of an FLRW universe when the electric field $E_A$ is identified with the cosmic scale factor $a$. The two Abelian gauge fields play distinct roles. The field strength of $A_\mu$ defines the conformal factor, while the field strength of $B_\mu$ defines the conserved source current. Their difference obeys the free Maxwell equation. For homogeneous electric fields along a fixed spatial direction, the initial value of $E_A-E_B$ is consequently preserved. Identical initial fields define a consistent sector of the two-field dynamics. On this sector the scalar map $a^2=-F_{\mu\nu}F^{\mu\nu}/(2\calE^2)$ assigns a spatially isotropic metric to a gauge configuration with a preferred direction.

In the identical field sector with $c_B=1$, the source equation reads $j''=2\Lambda a^2j$. Substitution of $j=-\calE a'$ and two integrations give $a'^2=4\alpha a+\beta+\Lambda a^4/3$. The conserved momentum associated with constant shifts of the source potential fixes $\rho_m a^3$. The Noether energy for translations of auxiliary time fixes $\rho_r a^4$. The factor of $a$ distinguishing the latter from the radiation energy in a comoving volume compensates the cosmological redshift. The quartic source coupling fixes the vacuum density $\rho_\Lambda=\Lambda/\kg$. For $\Lambda=0$ the current equation reduces to $j''=0$. For a prescribed constant $\Lambda$, separate conservation of matter and radiation is equivalent to the vanishing of $j''-2\Lambda a^2j$. These relations supply both an initial-data map and explicit solutions in the single-component and two-component limits.

A nonzero initial field difference $\calE \delta$ shifts the argument of the quartic interaction. In $H^2$ the resulting terms proportional to $a^{-1}$ and $a^{-2}$ have effective equations of state $w=-2/3$ and $w=-1/3$, respectively. Although these components are exotic from the perspective $\Lambda$CDM background evolution, they can appear when backreaction from non-linear structure formation is treated in the Buchert formalism~\cite{Buchert2000,BuchertLarenaAlimi2006,LarenaScaling}. It would be interesting to investigate whether there is a connection between the effective equation of state from backreaction and the non-identical fields in our construction. 

The source-field Maxwell coefficient $c_B=1+\varepsilon$ also contributes to the $a^{-2}$ amplitude. Once the action is fixed, both amplitudes depend on the same initial offset $\delta$. For $\Lambda>0$, the absence of both terms throughout a nonstatic expansion selects $\delta=\varepsilon=0$. At these values, a gauge with $A_\mu=B_\mu$ leaves a current-squared term and a quartic field-strength term. Interestingly, leading derivative and nonlinear corrections in low-energy QED have these operator structures. In the weak-field and slowly varying regime, the leading derivative correction from one-loop vacuum polarization is proportional to $F_{\mu\nu}\Box F^{\mu\nu}$~\cite{PichEFT1998,RavndalQED}, which is equivalent to $-2J_\mu J^\mu$ up to a total divergence. The leading nonlinear correction arises from the Euler-Heisenberg interaction and reduces to a term proportional to $(F_{\mu\nu}F^{\mu\nu})^2$~\cite{HE1936,Schwinger1951,Dunne2004} on a purely electric background. This correspondence motivates an investigation into the microscopic origin of the source dynamics. Of particular interest is whether integrating out charged matter fields in a two-field theory can reproduce the cancellation of the Maxwell terms in the identical field sector and determine the relative strength of the derivative and quartic interactions, thereby relating the effective cosmological constant to microscopic parameters.

The constraint structure and the linear spectrum about a homogeneous electric solution determine how this higher-derivative theory propagates perturbations~\cite{Woodard,PaisUhlenbeck1950,Smilga2017,MotohashiSuyama2015,MotohashiEtAl2016,Crisostomi2017}. An extension of the background map would have to identify gauge variables for the scalar, vector, and tensor perturbations of the metric~\cite{Bardeen1980,MalikPerturbations}. The relation of the present Ricci-sector construction to non-Abelian self-dual cosmological constructions~\cite{CarrilloGonzalezLipsteinNagy2024Cosmology,ArmstrongWilliams2026Nonperturbative,ArmstrongWilliams2026Spinors} and to the sourced Weyl double copy~\cite{Easson2021Sources,ArmstrongWilliams2025Sources} provides a further question for such an extension.

\section*{Acknowledgements}
This work is supported by the National Natural Science Foundation of China (No.12375059), and the Project of National Astronomical Observatories, Chinese Academy of Sciences (No.E4TG6601).

\renewcommand{\bibliography}[1]{}
\begingroup\linespread{0.98}\selectfont

\endgroup

\end{document}